%% file: arxiv.tex
\documentclass[11pt,a4paper]{article}

\usepackage[margin=2.5cm]{geometry}
\usepackage[T1]{fontenc}
\usepackage[numbers,sort&compress]{natbib}
\usepackage{amsmath,amssymb}
\IfFileExists{stix.sty}{\usepackage{stix}}{\IfFileExists{newtxmath.sty}{\usepackage{newtxtext,newtxmath}}{\usepackage{lmodern}}}
\usepackage{graphicx}
\usepackage{booktabs}
\usepackage{xcolor}
\usepackage{microtype}
\usepackage{tikz}
\usetikzlibrary{positioning,arrows.meta}
\usepackage{authblk}
\usepackage[hidelinks]{hyperref}

\makeatletter
\newcommand{\bibtouch}[2]{#2}
\AtBeginDocument{%
  \let\bib@orig@lbibitem\@lbibitem
  \def\@lbibitem[#1]#2{\bib@orig@lbibitem[#1]{#2}\bib@grab}%
  \let\bib@orig@bibitem\@bibitem
  \def\@bibitem#1{\bib@orig@bibitem{#1}\bib@grab}}
\long\def\bib@grab#1\end{\bib@split#1\bibitem\bib@stop}
\long\def\bib@split#1\bibitem#2\bib@stop{%
  \bib@link#1\par\bib@stop
  \if\relax\detokenize{#2}\relax\expandafter\bib@last\else\expandafter\bib@more\fi{#2}}
\long\def\bib@last#1{\end}
\long\def\bib@more#1{\bib@strip\bibitem#1\bib@stop}
\long\def\bib@strip#1\bibitem\bib@stop{#1\end}
\long\def\bib@link#1\par#2\bib@stop{%
  \global\let\bib@url\@empty
  \setbox\z@\hbox{\def\bibtouch##1##2{\gdef\bib@url{##1}}#1}%
  \ifx\bib@url\@empty #1\else\expandafter\href\expandafter{\bib@url}{#1}\fi\par}
\makeatother

\newlength{\tblwidth}
\newcommand{\FLT}{F_{\mathrm{LT}}}
\newcommand{\ebar}{\bar{e}}
\newcommand{\panel}[1]{\par\vspace{1pt}{\centering\small (#1)\par}}

\title{Read-Budget Determination from Per-Oligo Effective Coverage for DNA Fountain}

\author[1]{Jiyeon Park}
\author[2]{Hosung Park\thanks{Corresponding author.}}
\affil[1]{Institute of Information and Communication, Chonnam National University, Jeonnam-Gwangju 61186, Republic of Korea}
\affil[2]{Department of Intelligent Electronics and Computer Engineering, Chonnam National University, Jeonnam-Gwangju 61186, Republic of Korea}
\date{\vspace{-4ex}}

\begin{document}

\maketitle

\begin{abstract}
\normalsize
In deoxyribonucleic acid (DNA) storage, sequencing is a noisy channel returning random strand copies. In DNA Fountain, strands failing a Reed--Solomon check are discarded and a Luby transform (LT) code recovers the file, so reading is a packet erasure channel with unequal erasure probabilities. We determine the read budget, the reads needed for recovery, from each strand's coverage in one pilot run and the code's erasure curve. On six runs of two pools, the model reproduces the budget within 1.0\% on average and predicts other runs within 9\% and another code within about 11\%; uniform coverage underestimates it by 15--18\%.
\end{abstract}

\section{Introduction}\label{sec:intro}

Deoxyribonucleic acid (DNA) stores information far more densely and durably than magnetic or optical media and can be read with ever cheaper sequencing \citep{church2012,goldman2013}. A file is split into short synthetic DNA strands (oligos) kept in a pool; to read it, the pool is amplified by PCR and sequenced, and a decoder reassembles the file from millions of noisy reads \citep{erlich2017}. Seen from communication theory, synthesis, storage, and sequencing form a noisy channel, and the codes inside and across the oligos are its channel codes \citep{heckel2019,shomorony2022}.

Reads contain base errors from synthesis, PCR, and sequencing, and, more importantly for this paper, the oligos are unequally represented, mainly through synthesis bias and PCR stochasticity \citep{heckel2019,chen2020}. Storage systems therefore add a code inside each oligo that flags or repairs corrupted reads and a code across oligos that tolerates missing ones. DNA Fountain \citep{erlich2017}, a widely used design, combines a Reed--Solomon check inside each oligo with an LT code \citep{luby2002} across oligos, each oligo being one coded droplet; the file is recovered as long as not too many droplets are missing.

Two coupled quantities must be chosen before storage: how much redundancy to synthesize and how many reads to sequence, the read budget. Too few reads lose the file; too many waste sequencing. The outer code fixes how many droplets may be missing, but how many reads keep the loss that low depends on the channel. Finding it requires decoding pilot samples at many depths, which is costly and impossible for a code not yet synthesized, or a channel simulator, which is cheap but only as reliable as its assumptions. Simulators such as MESA \citep{Schwarz2020}, DeSP \citep{yuan2022}, DNA-Storalator \citep{chaykin2025}, and the digital twin DT4DDS \citep{gimpel2023,gimpel2024} draw copy numbers from simulated synthesis and PCR or a fitted, typically log-normal, distribution and base errors at measured rates, independently per base or, in DT4DDS, with positional and burst dependence. A laboratory comparison of codecs found that simulated decoding deviated from experiments mainly because uneven representation was not captured \citep{remschak2026}. Analytical work has expressed oligo loss through negative-binomial read counts \citep{Wang2023} and related the required depth to the spread of oligo abundances \citep{cao2025}, but stops at the oligo level. Three of their assumptions set the predicted budget but have not been checked against decoding: that coverage follows a uniform or fixed parametric distribution; that only how many oligos are missing matters, not which \citep{yuan2022}; and that the outer code's tolerance follows from its redundancy.

We test these assumptions with six sequencing runs of two DNA Fountain pools, each sequenced three times, and ask how well a single pilot run, a sequencing run of the pool made before the actual retrieval, predicts the read budget of later retrievals of the same pool and of a separately synthesized pool. We take the viewpoint of code design: the synthesis and sequencing workflow is given, and the code, a software choice, is optimized for it. Our two pools, made with one workflow but with different sequences and LT graphs, show nearly identical channel statistics (Section~\ref{sec:transfer}). With reads failing the per-oligo check discarded, the budget is set mostly by how unevenly oligos are represented among error-free reads and by the code's erasure tolerance, and only weakly by the pattern of base errors.

Our model describes decoding in two steps, from per-oligo abundance to missing oligos and from missing oligos to decoding failure. It needs only the per-oligo read counts of one pilot run and the erasure curve of the code, which depends on the code alone and can be computed before synthesis. Unlike simulators, it uses the measured coverage of every oligo instead of a parametric channel; unlike analytical work, it carries oligo loss through the code's actual erasure curve to the FER; and unlike decoding a pilot at many depths, it needs one run and also applies to codes not yet synthesized. It reproduces the reads needed for FER $=10^{-2}$ within 1.0\% on average and 3.4\% at most; a pilot run predicts this budget for the other runs of its pool within 9\%, as accurately as decoding the pilot at every depth, and for the other pool within about 11\%, so a code can be optimized for the workflow without new experiments. A closed form reduces the channel to the usable read fraction and the abundance spread. Against the data, uniform coverage underestimates the budget by 15--18\%, log-normal coverage with the measured spread by 2.8--6.3\%, and a tolerance taken from the code's redundancy by 30--39\%, whereas independent base errors change it by only 1.8--4.2\%. Repeated sequencing of the same pool calls for a retrieval margin of about 10\%, set mainly by run-to-run changes in the usable fraction; which droplets have the lowest coverage adds about $\pm2$\%, seen only by per-droplet erasure decoding.

\section{Data and decoding pipeline}\label{sec:data}

\textbf{Pools and sequencing.} The pools, their encoding, and the sequencing protocol are described in \citep{jeong2021}. Both follow the DNA Fountain format \citep{erlich2017}: each 152-nt oligo carries a 4-byte seed, a 32-byte payload, and two Reed--Solomon (RS) parity bytes, an RS(38,36) codeword over GF($2^8$), and is one droplet of a Luby transform (LT) code that encodes $K=16{,}050$ input segments into $M=18{,}000$ droplets. Both encode the same file with the same code parameters but different droplets, i.e., different LT graphs. The constrained pool (C) kept only droplets with 45--55\% GC content and homopolymers of at most three, the screening of DNA Fountain \citep{erlich2017}; the unconstrained pool (U) used the first 18{,}000 droplets generated. Both were synthesized by Twist Bioscience and sequenced three times on an Illumina MiSeq ($2\times150$\,nt), each run with its own PCR and library preparation. We label the runs C1--C3 and U1--U3 by date; C1, U1, and U3 were decoded in \citep{jeong2021,kim2024}.

\textbf{Decoding and evaluation.} Reads are assigned to samples by index, and reads closer in edit distance to an oligo of the other pool, a small admixture found mainly in the C runs, are excluded. Adapters are trimmed as in \citep{jeong2021} with fastp v0.20.1 \citep{chen2018fastp}, read pairs are merged with PEAR v0.9.11 \citep{zhang2014}, and only merged reads of length 152 are kept. Reads that fail the RS check are discarded, identical reads are clustered, and the surviving droplets are passed to a peeling LT decoder. To evaluate a read budget $N$, each trial takes the first $N$ pairs of an independent random ordering of all raw read pairs, so budgets within a trial are nested. The frame error rate FER$(N)$ is the failure fraction over 2000 trials for $N=77$K to 120K in steps of 1K; the mean erasure fraction is recorded at every $N$ in all 2000 trials. We report $N_{50}$ and $N_{0.01}$, the read counts at which FER falls to 0.5 and $10^{-2}$, interpolated between grid points linearly in FER and in $\log$ FER, respectively.

\begin{table}[t]
\caption{Sequencing runs. Raw: read pairs. Len-152: fraction of pairs that merge to 152\,nt. Error-free: fraction of these without edits. $u$: error-free length-152 reads per raw pair.}\label{tab:data}
\centering\small
\setlength{\tblwidth}{0.75\textwidth}\input{table1}
\end{table}

Among merged length-152 reads, the channel is essentially a low-rate substitution channel: substitutions occur at 0.08--0.10\% per base and insertions and deletions at about $10^{-5}$, because the length filter removes most indel-bearing reads. Errors are concentrated in few reads: reads with three or more edits are 11--15 times more frequent than an i.i.d.\ model with the same per-base rate predicts (Table~\ref{tab:err}).

\section{Effective-coverage model}\label{sec:model}

\begin{figure}[t]
\centering
\begin{tikzpicture}[
  box/.style={draw=black!70, rounded corners=1.5pt, align=center, font=\footnotesize,
              minimum height=10mm, text width=24mm, inner sep=2pt},
  mbox/.style={box, fill=blue!6},
  arr/.style={-{Stealth[length=1.6mm]}, black!70},
  node distance=5mm]
\node[box] (r) {Raw read\\pairs ($T$)};
\node[box, right=of r] (m) {Merge,\\keep length 152};
\node[box, right=of m] (rs) {RS(38,36)\\check, discard};
\node[box, right=of rs] (lt) {LT decoding};
\draw[arr] (r) -- (m); \draw[arr] (m) -- (rs); \draw[arr] (rs) -- (lt);
\node[mbox, below=7mm of r] (pi) {$\pi_i = w_i q_i$\\per oligo};
\node[mbox, right=of pi] (a) {Stage A\\$\ebar(N)$, Eq.~(\ref{eq:ebar})};
\node[mbox, right=of a] (b) {Stage B\\$\FLT(\ebar)$, Eq.~(\ref{eq:fer})};
\node[mbox, right=of b] (n) {$N_x$ and\\margin $\delta$};
\draw[arr] (pi) -- (a); \draw[arr] (a) -- (b); \draw[arr] (b) -- (n);
\draw[arr, dashed] ([xshift=-4mm]rs.south) -- ++(0,-2.5mm) -| (pi.north);
\draw[arr, dashed] ([xshift=2mm]lt.south) -- ++(0,-4mm) -| ([xshift=4mm]b.north);
\end{tikzpicture}
\caption{Decoding pipeline (top) and the two-stage model (bottom). The pilot run supplies the read share $w_i$ and error-free fraction $q_i$ of every oligo; the droplet set supplies $\FLT$.}\label{fig:pipe}
\end{figure}
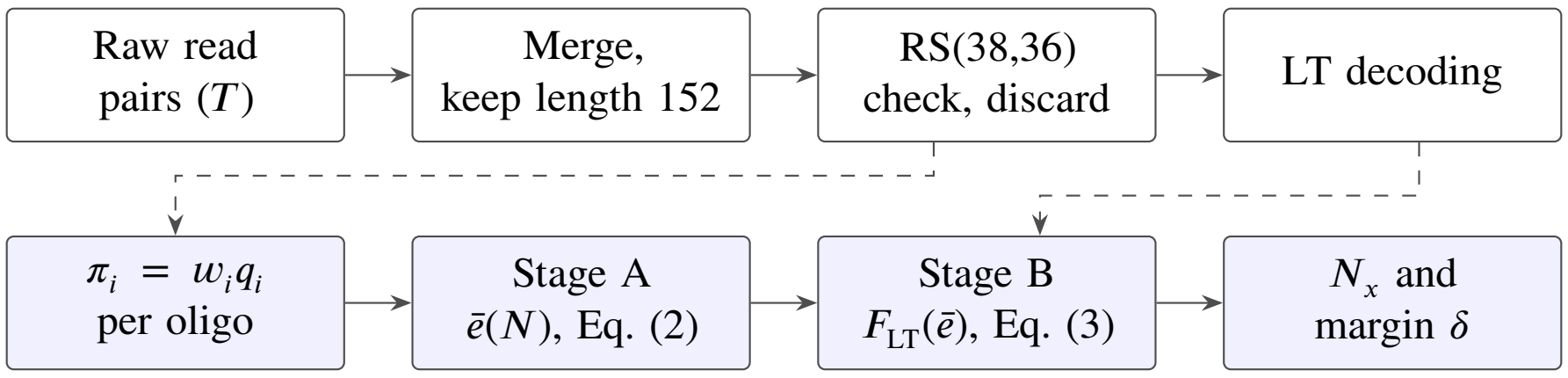

Fig.~\ref{fig:pipe} summarizes the pipeline and the model. Let $T$ be the number of raw read pairs in a run and $r_i$ the number of error-free length-152 reads of oligo $i$. We define the \emph{effective coverage share}
\begin{equation}
\pi_i = \frac{r_i}{T} = w_i\, q_i ,
\end{equation}
where $w_i$ is the share of raw read pairs that merge into length-152 reads of oligo $i$ and $q_i$ is the error-free fraction among them. Their sum $u=\sum_i \pi_i$ is the usable fraction in Table~\ref{tab:data}. A droplet is lost, or \emph{erased}, only if none of its error-free reads is sampled (the non-consensus decoding of Wang et al.~\citep{Wang2023}), so decoding depends on the reads only through which droplets are erased.

\textbf{Stage A: coverage to erasure.} For $N \ll T$, droplet $i$ is erased with probability $(1-\pi_i)^N \approx e^{-N\pi_i}$, so the expected erasure fraction is
\begin{equation}
\ebar(N) = \frac{1}{M}\sum_{i=1}^{M} e^{-N\pi_i}. \label{eq:ebar}
\end{equation}
Within a run this holds closely: in all six runs it matches the erasure fraction recorded in the decoding trials within 0.5--1.0\% over 77--100K reads.

\textbf{Stage B: erasure to FER.} Let $\FLT(\varepsilon)$ be the FER of the LT decoder when each droplet is erased independently with probability $\varepsilon$. We obtained $\FLT$ for the droplet set of each pool by running the peeling decoder used for the measurements on its LT graph, with 20{,}000 trials per point. The model is
\begin{equation}
\mathrm{FER}(N) \approx \FLT\bigl(\ebar(N)\bigr). \label{eq:fer}
\end{equation}
For the C droplet set, $\FLT^{-1}(10^{-2}) = 0.035$ and $\FLT^{-1}(0.5) = 0.051$; for the U droplet set, 0.047 and 0.059. Both sets follow the same degree distribution (screening kept 61--64\% of droplets at every degree); the difference reflects the two graph realizations.

\textbf{Reference models.} We compare with the assumptions of existing tools. Uniform coverage is the starting point of analytical error models \citep{Wang2023} and of capacity analyses of the sampling channel \citep{heckel2017}: with $\pi_i=u/M$, Eq.~\eqref{eq:ebar} gives $N_x^{\mathrm{unif}} = (M/u)\ln\bigl(1/\FLT^{-1}(x)\bigr)$, i.e., $N_{0.01}^{\mathrm{unif}}=3.35\,M/u$ for the C code and $3.06\,M/u$ for the U code. Simulators draw base errors independently \citep{Schwarz2020,yuan2022}; such an i.i.d.\ model with per-base rate $p$ replaces the error-free fraction by $(1-p)^{L}$ with $L=152$. To first order this scales every $\pi_i$ by $c=(1-p)^L/\bar q$, where $\bar q$ is the measured error-free fraction, so the predicted read count scales by $1/c$. For a one-error-correcting inner code, both become probabilities of at most one edit.

\begin{figure}[t]
\centering
\includegraphics[width=0.65\textwidth]{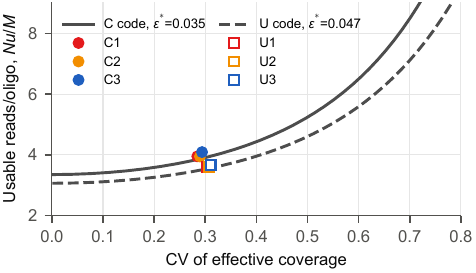}
\caption{Closed-form read budget \eqref{eq:gamma}: usable reads per oligo, $Nu/M$, needed to reach the erasure tolerance $\varepsilon^\ast$ of the C code (solid) and the U code (dashed), versus the CV of effective coverage. Markers: measured $N_{0.01}$ of the six runs at their sample CV (filled: C runs, open: U runs).}\label{fig:design}
\end{figure}

\textbf{Closed form for dispersed coverage.} Dispersed coverage is modelled as log-normal in DT4DDS ($\sigma=0.30$ for commercial synthesis \citep{gimpel2024}) and by Cao and Chen \citep{cao2025}, and as gamma copy numbers with Poisson reads, i.e., negative-binomial counts, by Wang et al.~\citep{Wang2023}. Suppose the $\pi_i$ follow a gamma distribution with mean $u/M$ and shape $k$, so that their coefficient of variation is $\mathrm{CV}=k^{-1/2}$. The Laplace transform of the gamma distribution turns \eqref{eq:ebar} into $\ebar(N)=(1+Nu/(Mk))^{-k}$, the zero-count probability used for oligo loss in \citep{Wang2023}, and mapping it through $\FLT$ gives the read budget at target FER $x$:
\begin{equation}
N_x = \frac{M}{u}\, k\Bigl[\bigl(\varepsilon_x^{\ast}\bigr)^{-1/k}-1\Bigr], \qquad \varepsilon_x^{\ast}=\FLT^{-1}(x). \label{eq:gamma}
\end{equation}
As $k\to\infty$, Eq.~\eqref{eq:gamma} reduces to the uniform result $(M/u)\ln(1/\varepsilon_x^{\ast})$. The budget then depends on the channel only through $u$ and CV, and on the outer code only through its erasure tolerance $\varepsilon_x^{\ast}$, the erasure fraction it tolerates at the target FER. This value acts as a specification of the code: it is computed once from the code's LT graph, independently of the channel. For both codes it lies far below the nominal redundancy $(M-K)/M=0.108$, which in \eqref{eq:gamma} would underestimate $N_{0.01}$ by 30--39\%. The log-normal case has no closed form and is evaluated numerically. Fig.~\ref{fig:design} plots \eqref{eq:gamma} for both codes.

\textbf{When erasures are not random.} Stage B, like redundancy design from the simulated number of lost droplets \citep{yuan2022}, assumes that the erased droplets form a random subset. In a real pool the droplets with the lowest $\pi_i$ are missing in most trials, so the erased set is largely the same from trial to trial, and whether decoding fails depends on where these droplets sit in the LT graph. To test this, we use \emph{per-droplet erasure decoding}: the same peeling decoder and droplet set as for $\FLT$, but in each trial droplet $i$ is erased with its own probability $e^{-N\pi_i}$ instead of a common $\ebar(N)$ (20{,}000 trials per run). Both give the same mean erasure fraction; only which droplets are erased differs. Losing all droplets of a segment (each segment lies in about 22) is negligible: fewer than $10^{-6}$ such events are expected above 96K reads.

\section{Results}\label{sec:results}

\subsection{Model versus measurement}\label{sec:accuracy}

\begin{figure}[t]
\centering
\begin{minipage}[t]{0.49\textwidth}
\includegraphics[width=\linewidth]{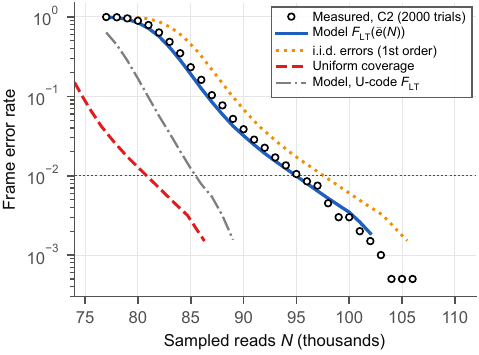}
\panel{a}
\end{minipage}\hfill
\begin{minipage}[t]{0.49\textwidth}
\includegraphics[width=\linewidth]{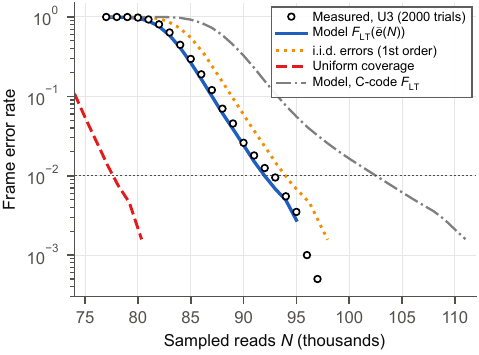}
\panel{b}
\end{minipage}
\caption{Measured FER (2000 trials per point) and model predictions for (a) C2 and (b) U3. Model: Eq.~\eqref{eq:fer} with the measured mean erasure fraction and the $\FLT$ of the pool's own droplet set; dash-dotted: the same erasure fractions mapped through the other pool's $\FLT$. Uniform coverage and i.i.d.\ errors as in Section~\ref{sec:model}. Dotted line: FER $=10^{-2}$.}\label{fig:fer}
\end{figure}

Fig.~\ref{fig:fer} compares the measured FER of one run of each pool with \eqref{eq:fer}, evaluated at the measured mean erasure fraction, and Table~\ref{tab:budget} lists all six runs. With the erasure curve of each pool's droplet set, the model reproduces $N_{0.01}$ within $-0.9$ to $+0.2$\% in five runs and $-3.4$\% for C3, and $N_{50}$ within $-0.8$ to $-0.2$\%; differences near 1\% are at the Monte Carlo resolution of 2000 trials. This tests the mapping from coverage to FER within a run; prediction across runs and codes follows in Sections~\ref{sec:replicate} and~\ref{sec:transfer}. The erasure curve must be that of the synthesized code: the other pool's $\FLT$ shifts $N_{0.01}$ by 10--13\% (dash-dotted curves in Fig.~\ref{fig:fer}).
The largest deviation, C3, lies in the tail. Above 96K reads, C3 failed in 207 trials against 99 predicted by \eqref{eq:fer}. Per-droplet erasure decoding accounts for most of this excess (173 failures) and brings $N_{0.01}$ within $-1.1$ to $+1.3$\% of the measurement in all six runs, comparable to the Monte Carlo uncertainty of about 1K (Table~\ref{tab:budget}). Count-based redundancy design redraws a random erased set per trial and so misses this tail.

\subsection{Coverage versus error-model realism}

Coverage heterogeneity dominates the read budget. With uniform coverage, the model underestimates $N_{0.01}$ by 15.0--18.1\% and $N_{50}$ by 13.2--14.5\% (Fig.~\ref{fig:fer}); at the budget that uniform coverage deems sufficient for FER $=10^{-2}$, decoding fails in over two thirds of trials in every run. The low-coverage tail sets the budget: at $N_{0.01}$, the 10\% of droplets with the lowest $\pi_i$ account for 38--42\% of the expected erasures.

The error model matters far less: Table~\ref{tab:err} shows that an i.i.d.\ model with the measured per-base rate underestimates the error-free fraction by 1.6--3.6 percentage points in all six runs, because the real errors are concentrated in a few reads. For detection-only decoding this makes the i.i.d.\ model \emph{pessimistic}, inflating the read budget by 1.8--4.2\%. With one-error correction the i.i.d.\ model instead overestimates the relevant fraction (at most one edit), and the bias becomes \emph{optimistic} by 0.3--0.6\%. The sign of the error-model bias thus depends on the decoder, while its size stays well below the coverage effect. The 11--15-fold excess of multi-edit reads matters instead for undetected errors and consensus decoders.

\begin{table}[t]
\caption{Error model versus measurement for length-152 reads (empirical/i.i.d.\ at the same per-base rate). $\Delta N$: change in predicted budget under the i.i.d.\ model, for detection-only (det.) and single-error-correcting (t=1) RS.}\label{tab:err}
\centering\small\setlength{\tabcolsep}{3pt}
\setlength{\tblwidth}{0.75\textwidth}\input{table2}
\end{table}

\subsection{Closed-form budget}

\begin{table*}[t]
\caption{Read budgets (thousands of reads). CV: fitted to the erasure curve (fit) or from per-oligo counts (sample). $N_{0.01}$ predictions, all with the pool's own $\FLT$: Eq.~\eqref{eq:fer}; per-droplet erasure decoding; Eq.~\eqref{eq:gamma} with fitted or sample CV; log-normal $\pi_i$ with the sample CV (log-n.); uniform coverage (unif.).}\label{tab:budget}
\centering\small
\input{table3}
\end{table*}

Fitting the gamma form of $\ebar(N)$ to the measured erasure fractions (equivalently to \eqref{eq:ebar}, which needs no decoding) over 77--100K reads gives CV $=0.30$--0.31 for the C runs and 0.32--0.33 for the U runs, and the fit stays within 0.9\% of the measured fraction over that range. Inserting them into \eqref{eq:gamma} gives $N_{0.01}$ within 1.0\% on average and 3.5\% at most, again for C3 (Table~\ref{tab:budget}), close to the full model \eqref{eq:fer}.

The fitted values are erasure-equivalent CVs. The sample CV, $\mathrm{std}(\pi_i)/\mathrm{mean}(\pi_i)$ with the Poisson term $1/\bar r$ ($\bar r=610$--900) removed, is 0.28--0.29 (C) and 0.30--0.31 (U), close to the log-normal spread of 0.27--0.30 reported for Twist pools \citep{gimpel2023,gimpel2024}, but consistently 0.016--0.019 below the fitted value; with it, Eq.~\eqref{eq:gamma} underestimates $N_{0.01}$ by 1.5--5.1\%. Because the offset is nearly constant, adding the mean offset of the other five runs brings \eqref{eq:gamma} within 0.9\% on average and 3.3\% at most, as close as the fitted CV. The shape of the distribution matters as well: a log-normal distribution with the sample CV, as in DT4DDS and Cao and Chen \citep{gimpel2024,cao2025}, underestimates $N_{0.01}$ by 2.8--6.3\% (Table~\ref{tab:budget}), because the measured lower tail is heavier: 3.4--4.6\% of oligos have less than half the mean coverage, against 1.9--2.9\% for a gamma and 1.0--1.6\% for a log-normal distribution with the same CV.

For the CVs of 0.38--1.15 reported for other workflows \citep{remschak2026}, Eq.~\eqref{eq:gamma} implies 1.3 to over 10 times the uniform budget. Dispersion costs as much as code design: at $\varepsilon^\ast=0.035$, raising CV from 0.3 to 0.5 adds 1.3 usable reads per oligo, as much as tightening $\varepsilon^\ast$ from 0.05 to 0.02 at CV $=0.3$.

\subsection{Replicate runs}\label{sec:replicate}

Within each pool, $N_{0.01}$ spans 8.2\% (C) and 8.7\% (U), more than $N_{50}$ (5.6\% and 7.4\%; Table~\ref{tab:budget}). Using each run as pilot for the other runs of its pool gives twelve pilot--retrieval pairs. The model \eqref{eq:fer} evaluated on the pilot predicts $N_{0.01}$ of the retrieval within $-8.5$ to $+7.7$\% (mean absolute error 4.8\%), and \eqref{eq:gamma} with the fitted CV within the same range. Decoding the pilot at every depth, the costly alternative, does no better ($-8.0$ to $+8.7$\%, mean 5.4\%), because the error is set by run-to-run variability rather than the model. To cover all twelve pairs, the model needs a margin of 9.2\%, per-droplet decoding 8.3\%, Eq.~\eqref{eq:gamma} with the sample CV 11.1\%, log-normal coverage 12.4\%, and uniform 28\%.

Most of the bulk variation follows from the usable fraction and the coverage spread, which change with each run's own PCR, a main source of coverage bias \citep{chen2020}. U3 needs 6.0\% and 7.0\% more reads than U1 at the median and at $10^{-2}$; its lower usable fraction (0.710 vs.\ 0.748) explains 88\% and 75\% of this. For C3 against C2, $u$ and the fitted CV predict a 1.3\% larger budget, close to the measured 1.5\% at the median but well below the 4.6\% at $10^{-2}$.

\begin{figure}[t]
\centering
\includegraphics[width=0.6\textwidth]{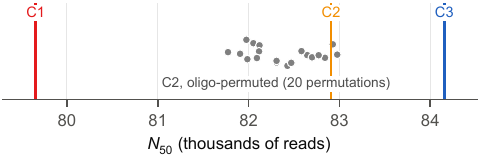}
\panel{a}\vspace{4pt}
\includegraphics[width=0.6\textwidth]{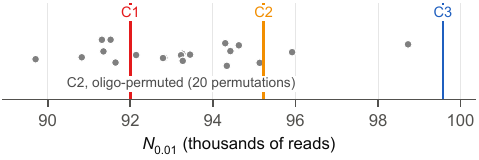}
\panel{b}
\caption{(a) $N_{50}$ and (b) $N_{0.01}$ of C2 under 20 random oligo permutations (grey, 2000 trials each, rescaled for the usable-read loss), compared with the measured values of C1, C2, and C3 (vertical lines).}\label{fig:perm}
\end{figure}

To isolate the effect of droplet placement, we decoded C2 again with its oligo labels permuted: every read of oligo $i$ is reassigned to oligo $\sigma(i)$ for a random permutation $\sigma$, with the same reads, errors, and sampling as the real run. This keeps the coverage distribution but changes which droplets have the lowest coverage. The identity permutation reproduces C2 exactly. In the others, 1.3\% of the usable reads are lost because each mate is regenerated separately on the new oligo, which changes bases within a few nucleotides of its 3$'$ end; we rescale $N$ for this loss. At the median, the permuted runs give $N_{50}=82.3\pm0.4$K (81.8--83.0K), compared with 82.9K for C2 itself and 79.7K and 84.2K for C1 and C3 (Fig.~\ref{fig:perm}a). Permutation does not reproduce the bulk shift between runs, because it cannot change $u$ or the coverage distribution. At FER $=10^{-2}$ the picture differs: the permuted runs give $N_{0.01}=93.2\pm2.0$K (89.7--98.7K), about twice the Monte Carlo noise of roughly 1K, and span most of the range of the real runs (Fig.~\ref{fig:perm}b). The tail of the budget thus depends on which droplets have the lowest coverage, as per-droplet erasure decoding in Section~\ref{sec:accuracy} already indicated, and this placement alone moves $N_{0.01}$ by about $\pm2$\%, enough to account for the excess of C3 at $10^{-2}$. The mean-erasure model \eqref{eq:fer} and the closed form \eqref{eq:gamma} do not see this part, whereas per-droplet erasure decoding does (Table~\ref{tab:budget}); it is small next to the 10\% margin. Of the 10\% of droplets with the lowest coverage in one run, 87--89\% are again among the lowest 10\% in the other runs of the pool, so a pilot identifies most of them.

\subsection{Designing the code for a given workflow}\label{sec:transfer}

When the code is optimized for a given workflow, no reads of a candidate code exist before synthesis. The two pools emulate this: they were synthesized and sequenced with the same workflow but carry different LT graphs of the same $(K,M)$. Their channels agree (Tables~\ref{tab:data} and~\ref{tab:err}; CV within 0.02), while the U code tolerates more erasures ($\varepsilon^\ast=0.047$ vs.\ 0.035), so the U runs need 8\% fewer reads at FER $=10^{-2}$ (88.3K vs.\ 95.6K). The steeper U curve also reorders runs: U3 needs more reads than C2 at the median (83.7K vs.\ 82.9K) but fewer at $10^{-2}$ (92.8K vs.\ 95.2K).
Using each run of one pool as the pilot for each run of the other (18 pairs), Eq.~\eqref{eq:gamma} with the pilot's $u$ and fitted CV and the target code's $\varepsilon^\ast$ predicts $N_{0.01}$ within $-11.4$ to $+11.1$\% (mean absolute error 4.2\%, vs.\ 4.7\% within a pool); all pairs beyond $\pm7$\% involve U3, whose usable fraction (0.710) is the lowest. With the pilot's own $\varepsilon^\ast$ instead, the mean error rises to 7.3\%. For code design, the channel statistics of one pilot run thus carry over to every candidate code, and only each code's $\varepsilon^\ast$ has to be computed.

\section{Design procedure and scope}\label{sec:design}

The results suggest a simple procedure for choosing the read budget. (i) Sequence one pilot run of the synthesized pool. (ii) Count the error-free length-152 reads of every oligo to obtain $\pi_i$, $u$, and the sample CV. For the closed form a small pilot suffices: each run, thinned to 0.5M raw reads (2.3--3.5\% of its reads, 20 error-free reads per oligo), still gives the Poisson-corrected sample CV within 0.001, whereas its uncorrected counts in \eqref{eq:ebar} would overestimate $N_{0.01}$ by about 10\%, falling to 4.3--4.8\% at 1M and 1.6--1.8\% at 2.4M reads; Eq.~\eqref{eq:ebar} therefore needs a deeper pilot than \eqref{eq:gamma}. (iii) Compute $\varepsilon^\ast$ of each candidate code from its LT graph, before synthesis. (iv) Evaluate \eqref{eq:ebar}--\eqref{eq:fer} to find the $N$ that meets the target FER, or \eqref{eq:gamma} from $u$ and either the fitted CV or the sample CV plus 0.017, the offset measured for this workflow. (v) Add a margin $\delta$ for retrieval-to-retrieval variability, set at the target FER, since $N_{50}$ can rank runs differently. A margin of 9.2\% covers all twelve pilot--retrieval pairs, which suggests $\delta\approx10$\% for routine retrievals, about 9K reads or less than 0.1\% of a MiSeq run; about $\pm2$\% of it reflects droplet placement, which \eqref{eq:fer} and \eqref{eq:gamma} ignore, and the rest mainly the usable fraction, which changes from run to run. A retrieval whose usable fraction is clearly below that of the pilot run, as for U3, needs roughly as many additional reads, in percent, as its deficit in $u$. Because Eqs.~\eqref{eq:fer}--\eqref{eq:gamma} separate code and channel, codes can be optimized from one pilot run by inserting each candidate's $\varepsilon^\ast$ and $M$ into \eqref{eq:gamma}; across our two codes, this held within $\pm11.4$\% (Section~\ref{sec:transfer}).

\textbf{Scope.} Both pools share one workflow, the code-design setting targeted here. Another code rate enters \eqref{eq:gamma} only through $M$ and $\varepsilon^\ast$, both known before synthesis, provided the pool size keeps the coverage spread; another workflow needs only a new pilot run. The model covers decoders that discard reads failing the RS check, as DNA Fountain does; consensus decoders \citep{jeong2021,kim2024} also need an error model.

\section{Conclusion}\label{sec:conclusion}

For DNA Fountain with RS-detection inner decoding, the read budget is set by the distribution of per-oligo effective coverage, a property of the synthesis and sequencing workflow, and by the erasure tolerance of the code. A two-stage model that joins the two reproduces measured decoding at FER $=10^{-2}$ within 1.0\% on average and 3.4\% at most. From one pilot run it predicts other retrievals within 9\%, as accurately as decoding the pilot at every depth, and a pool with another LT graph within about 11\%, so the code can be optimized for a workflow from one pilot run and each candidate's $\varepsilon^\ast$. Uniform coverage, log-normal coverage, and a tolerance taken from the code's redundancy underestimate the budget by 15--18\%, 3--6\%, and 30--39\%, whereas base errors change it by only a few percent. A margin of about 10\% covers retrieval variability, set mainly by the usable fraction of each run; which droplets have the lowest coverage adds about $\pm2$\%, seen only by per-droplet erasure decoding.

\bibliographystyle{unsrtnat}
\bibliography{refs}

\end{document}

%% file: table1.tex
\begin{tabular*}{\tblwidth}{@{\extracolsep{\fill}}lrccc@{}}
\toprule
Run & Raw (M) & Len-152 & Error-free & $u$ \\
\midrule
C1 & 14.20 & 0.858 & 0.901 & 0.772 \\
C2 & 17.42 & 0.828 & 0.901 & 0.746 \\
C3 & 17.40 & 0.825 & 0.896 & 0.739 \\
U1 & 21.24 & 0.840 & 0.890 & 0.748 \\
U2 & 21.32 & 0.847 & 0.897 & 0.760 \\
U3 & 15.62 & 0.789 & 0.900 & 0.710 \\
\bottomrule
\end{tabular*}

%% file: table2.tex
\begin{tabular*}{\tblwidth}{@{\extracolsep{\fill}}lccccc@{}}
\toprule
Run & Error-free & $\le$1 edit & $\ge$3 edits & $\Delta N$ (\%) & $\Delta N$ (\%) \\
    & emp./i.i.d. & emp./i.i.d. & ratio & det. & t=1 \\
\midrule
C1 & .901/.885 & .990/.993 & 11.3 & $+1.8$ & $-0.3$ \\
C2 & .901/.876 & .987/.992 & 14.7 & $+2.8$ & $-0.5$ \\
C3 & .896/.861 & .984/.990 & 14.4 & $+4.2$ & $-0.6$ \\
U1 & .890/.860 & .984/.990 & 12.8 & $+3.5$ & $-0.6$ \\
U2 & .897/.871 & .986/.991 & 13.7 & $+3.0$ & $-0.5$ \\
U3 & .900/.881 & .989/.993 & 11.8 & $+2.1$ & $-0.4$ \\
\bottomrule
\end{tabular*}

%% file: table3.tex
\begin{tabular*}{\tblwidth}{@{\extracolsep{\fill}}lccccccccccc@{}}
\toprule
 & & \multicolumn{2}{c}{CV} & $N_{50}$ & \multicolumn{7}{c}{$N_{0.01}$} \\
\cmidrule(lr){3-4}\cmidrule(l){6-12}
Run & $u$ & fit & sample & meas. & meas. & Eq.~(\ref{eq:fer}) & per-droplet & Eq.~(\ref{eq:gamma}), fit & Eq.~(\ref{eq:gamma}), sample & log-n. & unif. \\
\midrule
C1 & 0.772 & 0.30 & 0.28 & 79.7 & 92.0 & 91.2 & 92.9 & 91.1 & 89.6 & 88.6 & 78.0 \\
C2 & 0.746 & 0.31 & 0.29 & 82.9 & 95.2 & 94.9 & 96.4 & 94.8 & 93.3 & 92.2 & 80.8 \\
C3 & 0.739 & 0.31 & 0.29 & 84.2 & 99.6 & 96.2 & 98.5 & 96.1 & 94.5 & 93.3 & 81.5 \\
U1 & 0.748 & 0.32 & 0.30 & 79.0 & 86.7 & 86.8 & 86.8 & 86.9 & 85.2 & 84.2 & 73.7 \\
U2 & 0.760 & 0.33 & 0.31 & 78.0 & 85.4 & 85.6 & 85.7 & 85.7 & 84.1 & 83.0 & 72.5 \\
U3 & 0.710 & 0.33 & 0.31 & 83.7 & 92.8 & 92.0 & 92.4 & 92.0 & 90.3 & 89.1 & 77.6 \\
\bottomrule
\end{tabular*}